\documentclass[
  aps,
  prd,
  11pt,
  superscriptaddress,
  notitlepage,
  onecolumn,
  nofootinbib
]{revtex4-1}

\AtBeginDocument{\linespread{1.05}\selectfont}

\usepackage[
  a4paper,
  left=2.3cm,
  right=2.3cm,
  top=2.5cm,
  bottom=2.5cm
]{geometry}

\usepackage{microtype}
\usepackage{graphicx}
\usepackage[svgnames,dvipsnames]{xcolor}
\usepackage{orcidlink}
\usepackage{amssymb}
\usepackage{mathtools}

\graphicspath{{Figs/}}

\newcommand{\hias}{School of Fundamental Physics and Mathematical Sciences,
Hangzhou Institute for Advanced Study, University of Chinese Academy of Sciences,
Hangzhou 310024, China}
\newcommand{\bnu}{School of Physics and Astronomy,
Beijing Normal University, Beijing 100875, China}

\newcommand{\iu}{\mathrm{i}}

\begin{document}

\title{Angular Structure of Taiji's Resolving Power for the Transverse Scalar Mode of Gravitational Waves}

\author{Bo-Xuan Ge
\orcidlink{0000-0003-0738-3473}}
\email{bo-xuan.ge@ucas.ac.cn}
\affiliation{\hias}
\affiliation{\bnu}

\author{Zhoujian Cao\footnote{corresponding author}
\orcidlink{0000-0002-1932-7295}}
\email{zjcao@bnu.edu.cn}
\affiliation{\hias}
\affiliation{\bnu}

\begin{abstract}
We examine Taiji's sky-dependent resolving power
for the transverse scalar mode using a source-tracked
tensor-null response. Of 3240 chirp tracks surveyed,
123 satisfy a 90\% qualified sky-coverage requirement
at a scalar-fraction threshold of 0.5\%.
The qualified-fraction maps show a pronounced sixth
azimuthal harmonic, with broad threshold-limited
depressions and narrow features associated with
numerical conditioning. An ensemble Fourier analysis
separates the contributions of individual harmonic
amplitudes and cross-chirp phase coherence.
Over the tested midlatitude region, rigid reorientation
closely reproduces the breathing information and its
sixth-harmonic coherence, while differences in the
tensor response still affect threshold classifications.
These results clarify the angular structure of Taiji's
conditional scalar-mode resolving power.
\end{abstract}

\maketitle

\section{Introduction}
\label{sec:introduction}

In general relativity, gravitational waves in vacuum
carry only two tensor polarisations, conventionally
denoted by $+$ and $\times$. Additional polarisations
would signal gravitational dynamics beyond this tensor
sector~\cite{Nishizawa:2009bf}. One possibility is the
transverse scalar, or breathing, mode, which produces
an isotropic deformation in the plane perpendicular
to the direction of propagation. Such a mode arises
in scalar--tensor theories
~\cite{Wagoner:1970,Higashino:2023}
and gravitational quantum field theory
(GQFT)~\cite{Gao:2025aye}. Its observation would
not identify a unique theory of gravity, but would
provide evidence for an additional gravitational
degree of freedom.

Compact-object systems offer a rich variety of
gravitational-wave signals. Binary black-hole
mergers have been explored through numerical
relativity and observations
~\cite{Pretorius:2005gq,Campanelli:2005dd,
LIGOScientific:2016aoc}, as have binary neutron
stars
~\cite{Shibata:1999wm,Baiotti:2008ra,
LIGOScientific:2017vwq}.
Studies of head-on encounters, eccentric and
precessing binaries, unequal mass ratios and
environmental effects have broadened this picture
~\cite{CaoBinary:CaoLiu2011HeadOn,
CaoBinary:HanCao2011IMRI,
CaoBinary:CaoHan2017EccentricEOBNR,
CaoBinary:LiuEtAl2024PrecessingEccentric,
CaoBinary:ZhaoEtAl2024EMRI,
CaoBinary:YueCao2024IMRIWaveforms,
Zhang:2026buv}.
Boson-star dynamics and gravitational radiation
have also received considerable attention
~\cite{Croft:2022bxq,Evstafyeva:2022bpr,
Ge:2024fum,Ge:2024itl,Ge:2025btw,
Ge:2026wzh,Ge:2026kkq,Ge:2026fki,
Damour:2025oys,Brito:2025rld,
Evstafyeva:2024qvp}, alongside mixed
black-hole--boson-star systems
~\cite{Ning:2026qxs,Marks:2026xvo}.
These studies span both long inspirals and
short-lived encounters. Here we consider a
well-characterised chirp, for which the dominant
tensor signal provides the source direction and
frequency evolution needed to search for a weaker
breathing component.

Space-based interferometers offer a useful setting
for such a search. Their changing orbital geometry
allows the response to different polarisations
to evolve over the observation
~\cite{Hu:2017mde}.
Sagnac-based null-response channels have been
investigated for polarisation separation with
Taiji and LISA~\cite{Xu:2026kev}.
In our previous work~\cite{Ge:2026kyk}, we
extended the tensor-null construction to a tracked
chirping signal, with an unequal-arm $A/E$ tensor
normalisation. We studied the minimum resolvable
breathing strain fraction for a benchmark chirp
and the tensor leakage caused by errors in the
assumed source parameters.

The present work moves beyond that single track.
We ask how the resolving power depends jointly
on chirp parameters and sky position, and what
sets the angular structure of the resulting
sky maps. A direction failing the scalar-fraction
threshold is not necessarily one where the
tensor-null response is poorly conditioned.
Distinguishing these cases is essential before
interpreting the pattern. We therefore survey
the chirp-mass--initial-frequency plane, refine
the sky calculations for selected tracks, and
separate threshold failures from numerical
validity losses. We then examine the angular
harmonics and compare the full constellation
motion with simplified geometries to isolate
the role of annual reorientation.

The sky maps reveal broad threshold-limited
depressions at intermediate ecliptic latitudes
and narrow conditioning-limited bands at higher
latitudes. Both contribute to a pronounced sixth
azimuthal harmonic. Over the tested midlatitude
region, rigid reorientation closely reproduces
the breathing-information phase structure,
although departures from rigid motion still
matter near the resolving threshold. These
results clarify how Taiji's changing geometry
shapes its conditional resolving power for
the transverse scalar mode.

\section{Detector Response and Conditional Resolving Power}
\label{sec:method}

We adopt the dynamic Taiji response and source-tracked
tensor-null construction developed in our previous
work~\cite{Ge:2026kyk}, building on the null-response
method of Ref.~\cite{Xu:2026kev}. The calculation
includes the annual motion and arm-length variations
of the constellation. The breathing response is
evaluated in the tensor-null Sagnac channel, while
the tensor signal is normalised using the unequal-arm
$A/E$ network. We retain the same polarisation
conventions, instrumental noise model and
first-generation TDI response prescription.
Laser-frequency noise is assumed to be adequately
suppressed; only secondary instrumental noises
enter the forecasts.

The present study uses this framework to examine
the dependence of transverse-scalar resolving power
on chirp parameters and sky position. We briefly
recall the quantities needed for the calculation
before defining the sky-coverage statistics.

\subsection{Conditional resolving-power statistic}
\label{subsec:resolving_power}

We consider an identified tensor chirp accompanied
by a weak, co-propagating transverse-scalar component.
The sky position and tensor frequency evolution are
assumed to be known, and the breathing strain-amplitude
fraction is taken to be constant along the observed
track, as in Ref.~\cite{Ge:2026kyk}.

We write the chirp parameters as
$\mathbf{x}=(\mathcal{M}_c,f_0)$, where
$\mathcal{M}_c$ is the chirp mass and $f_0$ the
initial gravitational-wave frequency of the dominant
quadrupolar harmonic. The sky position is
$\Omega=(\beta,\lambda)$, with $\beta$ and
$\lambda$ denoting ecliptic latitude and longitude.
Taking $t$ as the time elapsed from the start of the
observation, $G$ as Newton's constant and $c$ as
the speed of light, the leading-order frequency is
\begin{equation}
    f(t)
    =
    \left[
        f_0^{-8/3}
        -
        \frac{256}{5}\pi^{8/3}
        \left(\frac{G\mathcal{M}_c}{c^3}\right)^{5/3}
        t
    \right]^{-3/8}.
    \label{eq:chirp_frequency}
\end{equation}
The corresponding squared-amplitude weight is
$
w(t)=\left[\frac{f(t)}{f_0}\right]^{4/3}.
$

Following Ref.~\cite{Ge:2026kyk}, we denote the
instantaneous noise-weighted tensor and breathing
responses by $\mathcal{K}_T$ and $\mathcal{K}_b$,
respectively. The former is constructed from the
polarisation-averaged unequal-arm $A/E$ network,
and the latter from the source-tracked tensor-null
Sagnac channel. Their accumulated information is
\begin{align}
    I_T(\mathbf{x},\Omega)
    &=
    \int_{\mathcal{T}_T}
    w(t)\mathcal{K}_T[f(t),t;\Omega]\,dt,
    \nonumber\\
    I_b(\mathbf{x},\Omega)
    &=
    \int_{\mathcal{T}_b}
    w(t)\mathcal{K}_b[f(t),t;\Omega]\,dt.
\end{align}
The responses are evaluated at the instantaneous
chirp frequency and detector configuration.
The intervals $\mathcal{T}_T$ and $\mathcal{T}_b$
contain the valid tensor and breathing response
samples, respectively. We use segmented
trapezoidal integration, without bridging
rejected time intervals.

For a reference tensor signal-to-noise ratio
$\rho_T$ and a prescribed breathing-channel
threshold $\rho_b^\star$, the minimum resolvable
scalar strain fraction is
\begin{equation}
    \boxed{
    \epsilon_{b,\min}(\mathbf{x},\Omega)
    =
    \frac{\rho_b^\star}{\rho_T}
    \sqrt{
        \frac{I_T(\mathbf{x},\Omega)}
             {I_b(\mathbf{x},\Omega)}
    }
    }.
    \label{eq:minimum_scalar_fraction}
\end{equation}
Throughout this work, we adopt
$\rho_T=1000$ and $\rho_b^\star=5$.
The tensor amplitude is normalised separately
for each chirp and sky direction. Thus
$\epsilon_{b,\min}$ measures conditional
detector resolving power, rather than the
detectability of a source at a fixed distance.
The adopted SNR threshold is not a statistically
calibrated detection criterion.

The tensor-null construction is monitored through
the geometrical conditioning factor
\begin{equation}
    \chi(f,t)
    =
    \frac{
        \left\|
        \mathbf{R}^{\rm Sag}_+(f,t)
        \times
        \mathbf{R}^{\rm Sag}_\times(f,t)
        \right\|
    }{
        \left\|\mathbf{R}^{\rm Sag}_+(f,t)\right\|
        \left\|\mathbf{R}^{\rm Sag}_\times(f,t)\right\|
    },
    \label{eq:conditioning}
\end{equation}
Here $\mathbf{R}^{\rm Sag}_+$ and
$\mathbf{R}^{\rm Sag}_\times$ are the complex
three-channel Sagnac response vectors to the two
tensor polarisations, $\times$ denotes their
vector cross product, and $\|\cdot\|$ is the
Hermitian Euclidean norm. This is the quantity
denoted by $q_t$ in Ref.~\cite{Ge:2026kyk}.
Breathing-response samples with $\chi<0.05$
are excluded.

We also require finite, positive tensor and
breathing information and a valid $A/E$ noise
covariance. Its pseudoinverse uses a relative
eigenvalue floor of $10^{-14}$. The retained
observing duration is calculated from intervals
where both responses are valid and must cover
at least 95\% of the nominal one-year observation.
Only chirps that remain below
$f_{\rm stop}=0.09\,{\rm Hz}$ for the full year
are considered.

\subsection{Chirp selection and sky statistics}
\label{subsec:sky_statistics}

We survey a regular $40\times81$ grid covering
\begin{equation}
    0.1\leq\mathcal{M}_c/M_\odot\leq9.85,
    \qquad
    40\leq f_0/{\rm mHz}\leq60.
    \label{eq:chirp_grid}
\end{equation}
The initial sky grid contains $48\times96$
equal-solid-angle directions.

For the $i$th chirp, we define a validity
indicator $V_i(\Omega)$, equal to one when
the numerical criteria described above are
satisfied and zero otherwise. The corresponding
qualification indicator is
\begin{equation}
    Q_i(\Omega)
    =
    \begin{cases}
    1, &
    V_i(\Omega)=1
    \ \text{and}\
    \epsilon_{b,\min}(\mathbf{x}_i,\Omega)
    <\epsilon_\star,\\
    0, & \text{otherwise},
    \end{cases}
    \label{eq:qualification_indicator}
\end{equation}
where $\epsilon_\star=0.005$.
An invalid point is excluded from the
qualification test rather than assigned an
arbitrarily large scalar fraction.

The qualified sky coverage of an individual
chirp is
\begin{equation}
    C_Q(\mathbf{x}_i)
    =
    \frac{1}{N_\Omega}
    \sum_{\Omega}Q_i(\Omega),
    \label{eq:track_coverage}
\end{equation}
where $N_\Omega$ is the number of equal-area
sky cells. We select tracks satisfying
\begin{equation}
    C_Q(\mathbf{x}_i)\geq0.90.
    \label{eq:coverage_selection}
\end{equation}

The coarse survey yields 123 selected chirps.
Each is subsequently re-evaluated on a
$384\times768$ sky grid, containing
294\,912 directions. The remaining 3117
tracks are not included in this refinement.

For the finer grid, we sample
$u=\sin\beta$ and $\lambda$ uniformly
at cell centres:
\begin{align}
    u_j
    &=
    -1+\frac{2(j+1/2)}{384},
     &j=0,\ldots,383,
    \nonumber\\
    \lambda_k
    &=
    \frac{2\pi(k+1/2)}{768},
     &k=0,\ldots,767,
    \label{eq:equal_area_grid}
\end{align}
with $\beta_j=\arcsin u_j$.
Since $d\Omega=d\lambda\,d(\sin\beta)$,
all sky cells have equal solid angle.

At a fixed sky position, we define the valid
and qualified fractions across the selected
chirps as
\begin{align}
    F_V(\Omega)
    =
    \frac{1}{N_{\rm sel}}
    \sum_{i=1}^{N_{\rm sel}}V_i(\Omega),
    \qquad
    F_Q(\Omega)
    =
    \frac{1}{N_{\rm sel}}
    \sum_{i=1}^{N_{\rm sel}}Q_i(\Omega),
\end{align}
where $N_{\rm sel}=123$.
Unlike $C_Q$, which measures the sky coverage
of a single chirp, these quantities measure
the fraction of selected chirps satisfying
the respective criteria at a given direction.

We also introduce the qualified fraction
among valid tracks,
\begin{equation}
    F_{Q|V}(\Omega)
    =
    \frac{
        \sum_i Q_i(\Omega)
    }{
        \sum_i V_i(\Omega)
    },
    \qquad
    \sum_i V_i(\Omega)>0.
    \label{eq:conditional_qualified_fraction}
\end{equation}
The three fractions obey
\begin{equation}
    F_Q(\Omega)
    =
    F_V(\Omega)F_{Q|V}(\Omega),
    \label{eq:fraction_identity}
\end{equation}
where the conditional fraction is defined.
This distinction allows failures of the
scalar-fraction threshold to be separated
from failures of the numerical validity
criteria. In particular, an invalid response
does not by itself establish a physical
blind direction.

The numerical setup and selection criteria
are summarised in Table~\ref{tab:setup}.

\begin{table}[t]
\caption{
Numerical configuration and selection criteria
for the conditional resolving-power survey.
}
\label{tab:setup}
\begin{ruledtabular}
\begin{tabular}{ll}
Quantity & Adopted value \\
\hline
Nominal arm length & $3\times10^9\,{\rm m}$ \\
Observation duration & $1$ Julian year \\
Time sampling & $48$ samples/day \\
Time nodes & $17\,533$ \\
Frequency limit & $0.09\,{\rm Hz}$ \\
Tensor SNR $\rho_T$ & $1000$ \\
Breathing SNR $\rho_b^\star$ & $5$ \\
Scalar-fraction cut $\epsilon_\star$ & $0.005$ \\
Conditioning cut $\chi$ & $0.05$ \\
$A/E$ eigenvalue floor & $10^{-14}$ (relative) \\
Minimum retained duration & $95\%$ \\
Track coverage requirement & $90\%$ \\
Coarse chirp grid & $40\times81$ \\
Coarse sky grid & $48\times96$ \\
Selected chirps & $123$ \\
Refined sky grid & $384\times768$ \\
\end{tabular}
\end{ruledtabular}
\end{table}

\section{Chirp-Parameter Region with High Sky Coverage}
\label{sec:chirp_region}

We begin by examining the qualified sky coverage across
the chirp-mass--initial-frequency plane. The survey
contains 3240 tracks on a $40\times81$ grid, spanning
$0.1\leq\mathcal{M}_c/M_\odot\leq9.85$ and
$40\leq f_0/{\rm mHz}\leq60$. For each track, the
coverage $C_Q$ is evaluated over 4608 equal-area
sky directions.

\begin{figure}[t]
    \centering
    \includegraphics[width=0.75\columnwidth]
    {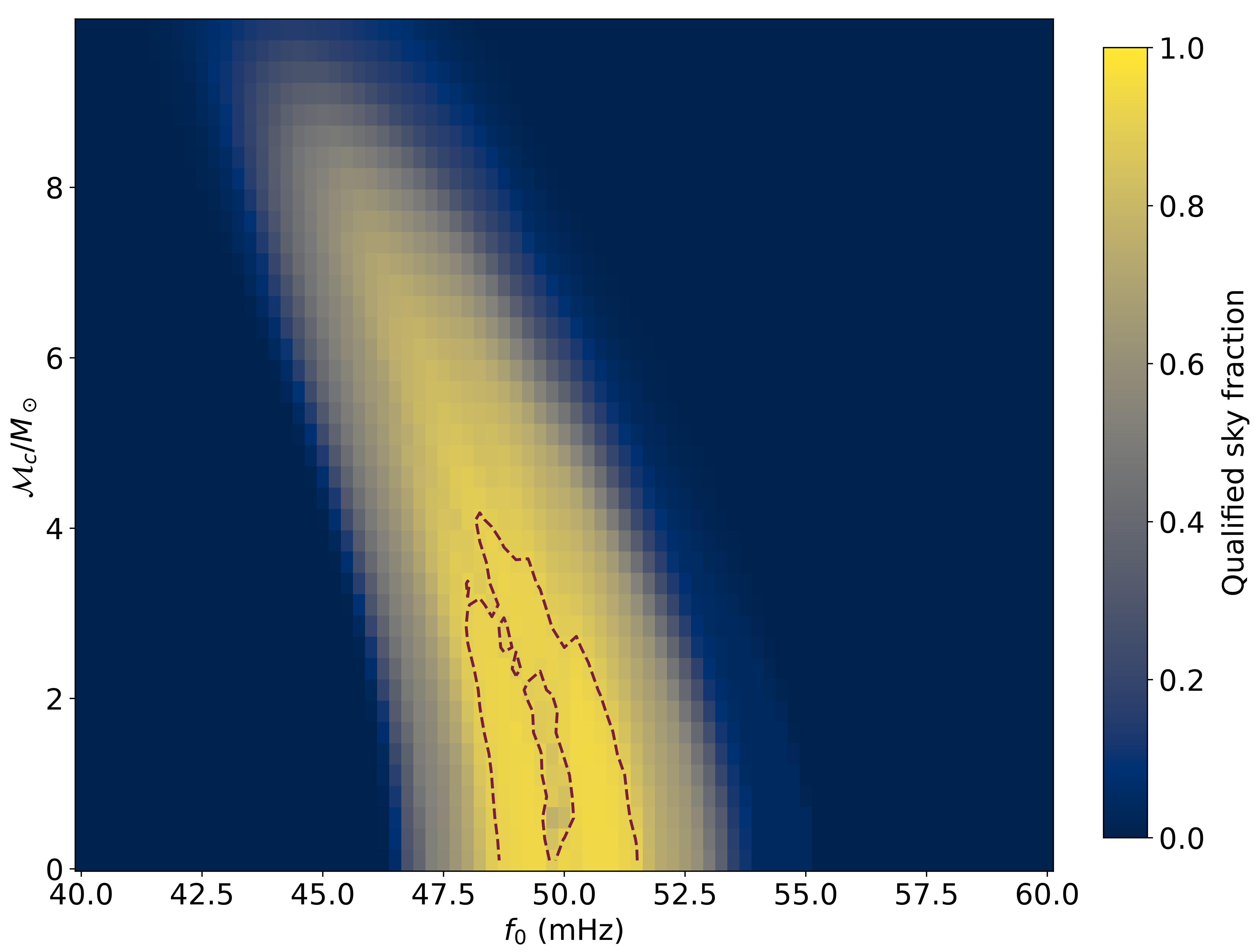}
    \caption{
    Qualified sky coverage $C_Q$ across the
    chirp-mass--initial-frequency plane.
    Each pixel represents the fraction of 4608
    equal-area sky directions satisfying the
    response-validity criteria and
    $\epsilon_{b,\min}<0.005$, at a reference
    tensor SNR of $\rho_T=1000$.
    The dashed contour indicates $C_Q=0.90$.
    Of the 3240 sampled tracks, 123 satisfy
    this coverage requirement.
    }
    \label{fig:chirp_parameter_map}
\end{figure}

Figure~\ref{fig:chirp_parameter_map} shows the resulting
distribution. Appreciable coverage is concentrated in a
curved band, which shifts towards lower initial frequencies
as the chirp mass increases. The dashed contour marks
the adopted $C_Q=0.90$ threshold. Only 123 of the
3240 tracks meet this criterion. They lie within
\begin{equation}
    0.10\leq\mathcal{M}_c/M_\odot\leq4.10,
    \qquad
    48.00\leq f_0/{\rm mHz}\leq51.50,
\end{equation}
although not every grid point within these bounds
qualifies. The selected region is narrow and has a
rather uneven boundary.

The dark regions of Fig.~\ref{fig:chirp_parameter_map}
do not all have the same origin. In particular, 261
tracks reach the imposed frequency limit of
$0.09\,{\rm Hz}$ before completing one year and are
excluded from the response calculation. For the
remaining tracks, low coverage may arise from
insufficient scalar resolving power or from the
response-validity cuts. The map should therefore
be read as a conditional coverage survey, not as
an unrestricted sensitivity map.

We next recompute the 123 selected tracks on a finer
$384\times768$ equal-area sky grid, with 294\,912
directions per track. All 123 remain above the
90\% threshold. Their refined coverage ranges from
90.5619\% to 95.6177\%, with a median of 93.4333\%.
The mean coverage increases from 92.2286\% on the
coarse grid to 93.3101\% on the finer grid.

The selection thus survives this increase in angular
resolution, despite the modest change in coverage.
The other 3117 tracks were not re-evaluated, so this
comparison does not establish convergence across the
entire parameter plane. In what follows, we restrict
attention to the 123 selected tracks and examine how
their qualified coverage is distributed across the sky.

\section{Sky-Dependent Resolving Power and Distinct Loss Mechanisms}
\label{sec:sky_dependence}

\begin{figure*}[t]
    \centering
    \includegraphics[width=0.8\textwidth]
    {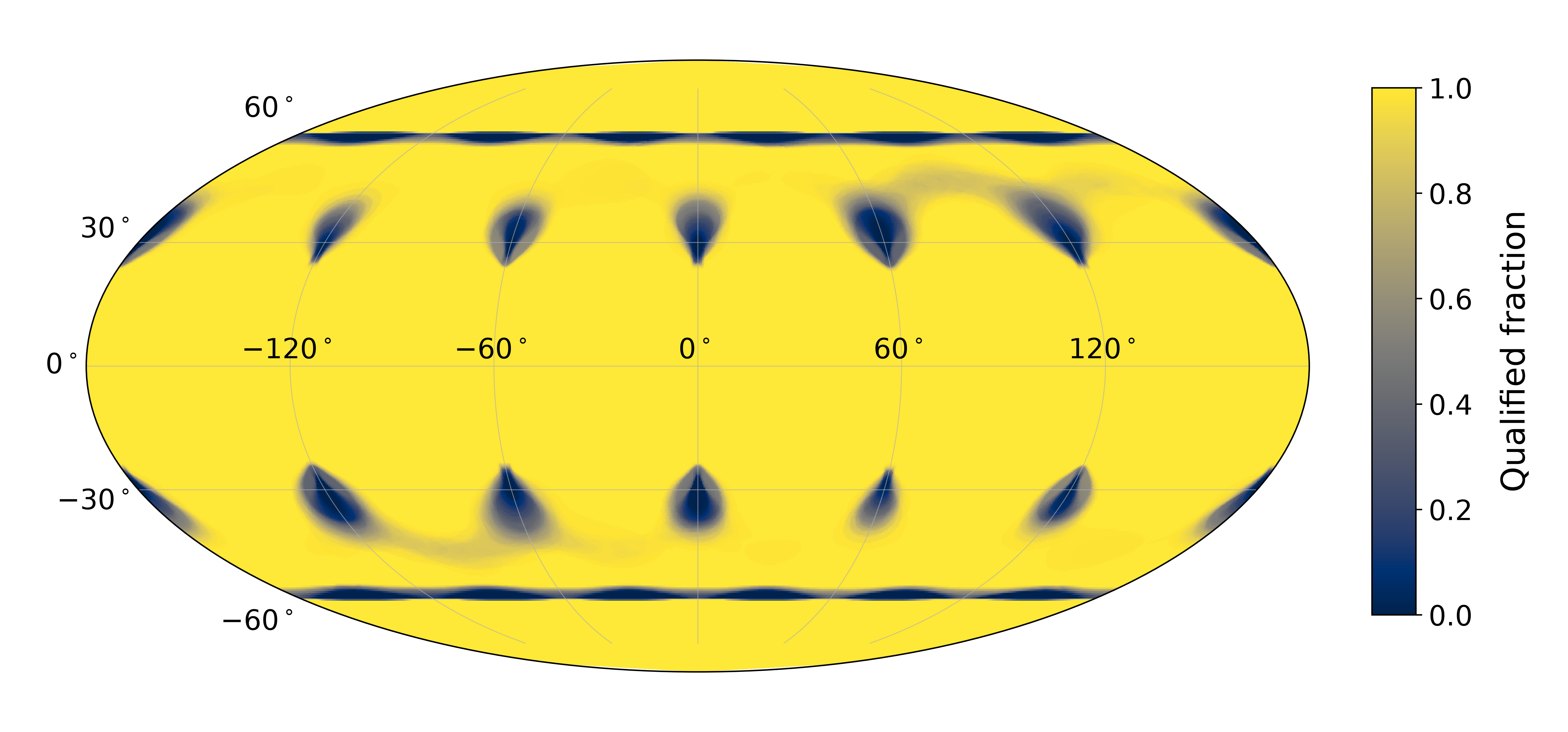}

    \par\vspace{0.5em}

    \includegraphics[width=0.8\textwidth]
    {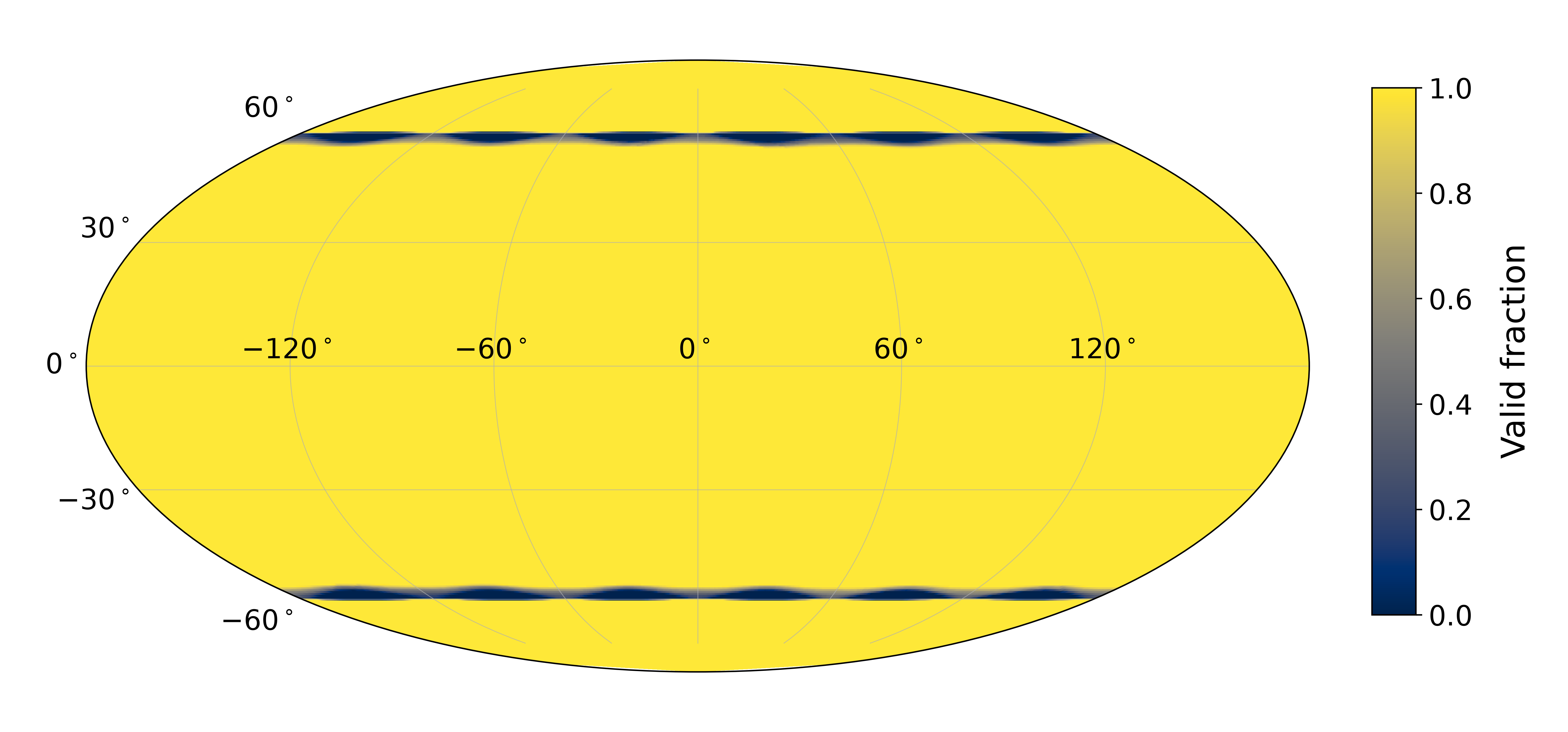}
    \caption{
    Qualified fraction $F_Q$ (upper) and valid
    fraction $F_V$ (lower) across the sky for
    the 123 selected chirps. Both maps contain
    294\,912 equal-area directions and share the
    same colour scale. The midlatitude depressions
    in $F_Q$ occur where all tracks remain valid,
    while the narrow higher-latitude bands are
    associated with the adopted response-validity
    criteria.
    }
    \label{fig:sky_fractions}
\end{figure*}

We examine the sky-dependent performance of the 123
selected chirps using the high-resolution grid of
294\,912 equal-area directions. Figure~\ref{fig:sky_fractions}
shows the qualified fraction $F_Q$ and the valid
fraction $F_V$. The former counts tracks satisfying
both the numerical validity criteria and the
scalar-fraction threshold, whereas the latter
counts only those passing the validity criteria.

The selected chirps qualify over much of the sky.
The all-sky mean fractions are
$\langle F_Q\rangle=0.9331$ and
$\langle F_V\rangle=0.9742$.
At 79.94\% of the sky directions, all 123 tracks
qualify; at 88.17\%, at least 90\% of them qualify.
These figures describe the selected chirp ensemble
and should not be interpreted as astrophysical
detection probabilities.

The departures from full coverage are concentrated
in two distinct latitude regions. Around
$|\beta|\simeq25^\circ$--$45^\circ$,
Fig.~\ref{fig:sky_fractions} shows a series of
longitude-dependent depressions in $F_Q$ that
are absent from $F_V$. In both the
$25^\circ$--$35^\circ$ and
$35^\circ$--$45^\circ$ bands, every track
satisfies the numerical validity criteria.
Yet the mean qualified fractions are only
85.44\% and 87.11\%, respectively.
The losses in these bands come entirely from
valid responses that fail the adopted
scalar-fraction threshold.

A different pattern appears near
$|\beta|\simeq55^\circ$--$60^\circ$.
Here the mean valid and qualified fractions
are both 50.39\%. Thus every valid track--sky
pair in this band also meets the resolving-power
threshold. The remaining 49.61\% are excluded
by the numerical validity criteria. A weaker
version of the same behaviour occurs between
$60^\circ$ and $75^\circ$. Earlier response
diagnostics associate these exclusions with
poor conditioning of the tensor-null construction.
They do not establish physical blind directions
of the detector.

The distinction can be expressed as
\begin{equation}
    1-F_Q
    =
    (1-F_V)+(F_V-F_Q),
    \label{eq:sky_loss_decomposition}
\end{equation}
where the two terms on the right represent
invalid tracks and valid tracks that fail
the scalar-fraction threshold, respectively.
Table~\ref{tab:latitude_losses} gives this
decomposition in latitude bins.

\begin{table*}[t]
\caption{
Latitude-binned valid and qualified fractions for
the 123 selected chirps. Both hemispheres are included.
Sky area is the fraction represented by the equal-area
grid cells in each bin; all other percentages refer
to track--sky pairs within that bin. The two loss
columns give $1-\langle F_V\rangle$ and
$\langle F_V\rangle-\langle F_Q\rangle$,
respectively.
}
\label{tab:latitude_losses}
\begin{ruledtabular}
\begin{tabular}{cccccc}
$|\beta|$ (deg) &
Sky area (\%) &
$\langle F_V\rangle$ (\%) &
$\langle F_Q\rangle$ (\%) &
Invalid (\%) &
Valid, not qualified (\%) \\
\hline
$0$--$15$   & 26.04 & 100.00 & 100.00 & 0.00 & 0.00 \\
$15$--$25$  & 16.15 & 100.00 & 99.76  & 0.00 & 0.24 \\
$25$--$35$  & 15.10 & 100.00 & 85.44  & 0.00 & 14.56 \\
$35$--$45$  & 13.54 & 100.00 & 87.11  & 0.00 & 12.89 \\
$45$--$50$  & 5.73  & 100.00 & 97.97  & 0.00 & 2.03 \\
$50$--$55$  & 5.21  & 100.00 & 99.86  & 0.00 & 0.14 \\
$55$--$60$  & 4.69  & 50.39  & 50.39  & 49.61 & 0.00 \\
$60$--$75$  & 9.90  & 97.40  & 97.40  & 2.60 & 0.00 \\
$75$--$90$  & 3.65  & 100.00 & 100.00 & 0.00 & 0.00 \\
\end{tabular}
\end{ruledtabular}
\end{table*}

Across all 36\,274\,176 selected track--sky pairs,
2.5831\% are invalid and a further 4.1068\%
are valid but do not qualify. Their sum,
6.6899\%, is the total unqualified fraction.
These are fractions of the pooled track--sky
sample, not separate fractions of the celestial
sphere.

The conditional fraction $F_{Q|V}$, shown in
Appendix~\ref{app:conditional_sky}, gives the
qualified proportion after invalid tracks have
been excluded from the denominator.

The two loss mechanisms produce different
features in the sky maps. The midlatitude
depressions reflect the resolving-power threshold
within the valid response domain; the narrow
higher-latitude bands largely trace the boundary
imposed by the numerical eligibility conditions.
Both contribute to the angular structure of $F_Q$.
We turn next to its azimuthal harmonics and their
relation to the annual motion of the Taiji
constellation.

\section{Angular Structure of the Scalar-Mode Resolving Power}
\label{sec:angular_structure}

The repeated depressions in
Fig.~\ref{fig:sky_fractions} suggest
an underlying angular pattern.
We first examine the azimuthal harmonics
of the qualified fraction, then turn
to the continuous breathing information
to investigate phase coherence across
the selected chirps.

\subsection{Azimuthal harmonics of the qualified fraction}
\label{subsec:angular_harmonics}

We examine the angular structure of the qualified
fraction $F_Q(\beta,\lambda)$ through a Fourier
decomposition in ecliptic longitude $\lambda$
at fixed latitude $\beta$.

Each latitude ring contains $N_\lambda=768$
longitude samples,
$\lambda_k=2\pi(k+1/2)/N_\lambda$, as defined
in Eq.~\eqref{eq:equal_area_grid}.
Here $k=0,\ldots,N_\lambda-1$ is the sample
index, and longitude is measured in radians.
The complex Fourier coefficient of integer
harmonic order $m$ is
\begin{equation}
    c_m[F_Q](\beta)
    =
    \frac{1}{N_\lambda}
    \sum_{k=0}^{N_\lambda-1}
    F_Q(\beta,\lambda_k)
    e^{-\iu m\lambda_k},
    \label{eq:FQ_fourier}
\end{equation}
where $\iu^2=-1$.

For each positive harmonic order $m$, we
write the coefficient in amplitude--phase form,
\begin{equation}
    \begin{aligned}
    c_m[F_Q](\beta)
    &=
    \frac{A_m[F_Q](\beta)}{2}
    e^{\iu\psi_m[F_Q](\beta)},\\
    A_m[F_Q](\beta)
    &=
    2|c_m[F_Q](\beta)|,\\
    \psi_m[F_Q](\beta)
    &=
    \arg c_m[F_Q](\beta).
    \end{aligned}
    \label{eq:FQ_harmonic_amplitude}
\end{equation}
Here $A_m$ is the harmonic amplitude,
while $\psi_m$ is its phase, given by
the argument of the complex coefficient.
The phase is defined modulo $2\pi$,
and is undefined when the coefficient
vanishes.

Since $F_Q$ is real, the positive and
negative Fourier orders combine into
the real contribution
\begin{equation}
    A_m[F_Q](\beta)
    \cos\left[
        m\lambda+\psi_m[F_Q](\beta)
    \right].
\end{equation}
The amplitude measures the strength of
the angular modulation, while the phase
sets the longitude of its peaks and
troughs. The $m$th harmonic repeats
every $2\pi/m$ in longitude. This is
the phase of an angular pattern, not
the temporal phase of a gravitational
wave.

\begin{figure}[t]
    \centering
    \includegraphics[width=0.7\columnwidth]
    {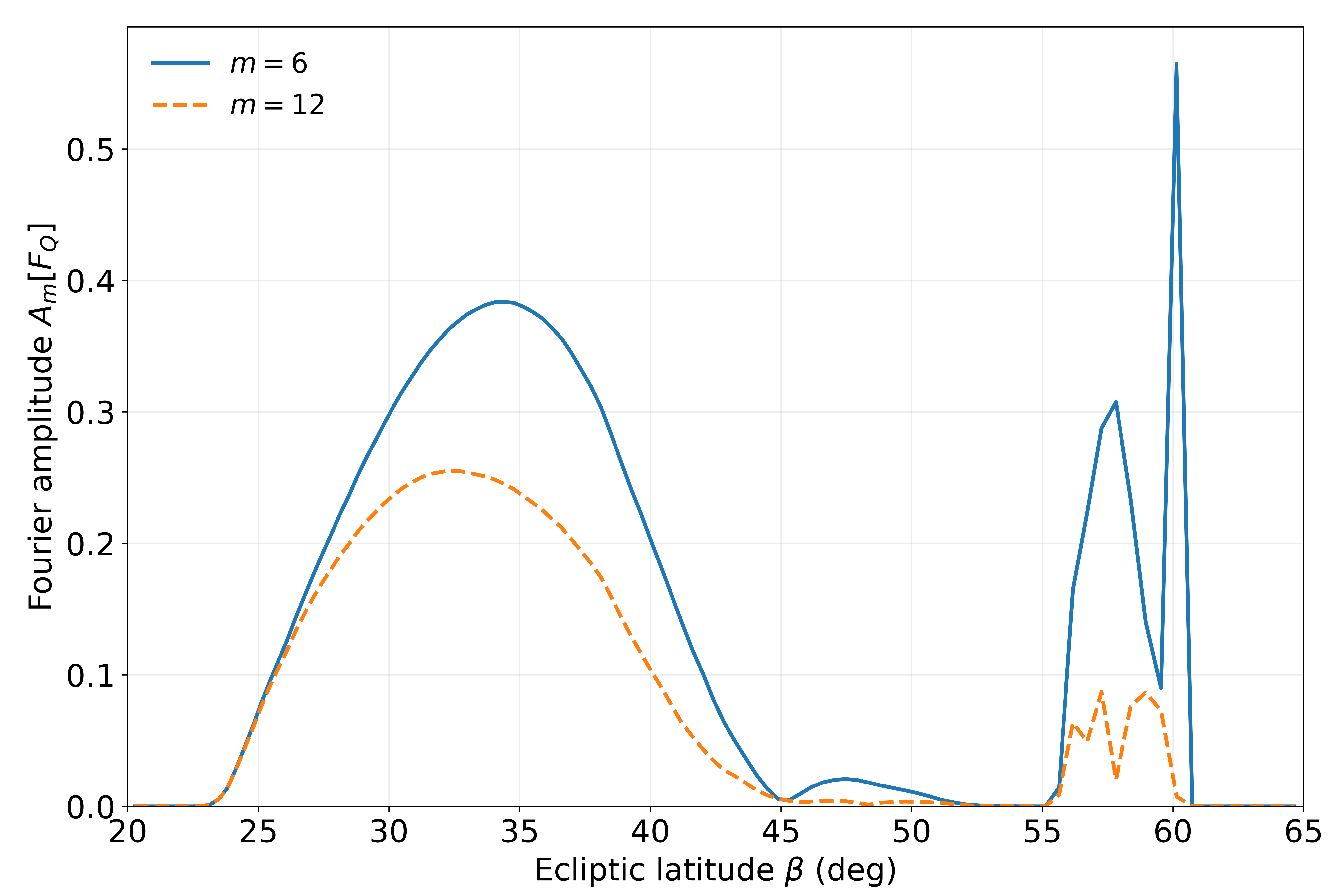}
    \caption{
    Sixth and twelfth azimuthal Fourier
    amplitudes of the qualified fraction
    $F_Q$, evaluated using 768 longitudes
    per latitude ring.
    }
    \label{fig:angular_harmonics}
\end{figure}

Figure~\ref{fig:angular_harmonics} shows
the sixth and twelfth harmonic amplitudes
over the northern midlatitude and
high-latitude regions. The sixth harmonic
has a broad maximum at
$\beta\simeq34.4^\circ$, where
$A_6[F_Q]\simeq0.384$. The twelfth
harmonic peaks near $32.3^\circ$,
with $A_{12}[F_Q]\simeq0.255$.
A narrower sixth-harmonic peak appears
near $60^\circ$, reaching approximately
0.565.

The broad midlatitude enhancement and
the narrow high-latitude peak have
different origins. At intermediate
latitudes, all 123 selected chirps
satisfy the numerical validity criteria,
so the longitude dependence of $F_Q$
comes from the scalar-fraction threshold.
Near $60^\circ$, the qualified fraction
closely follows the valid fraction,
and the sharp feature largely reflects
the numerical validity cuts.

These amplitudes describe the angular
structure of the qualification map.
We next examine whether the sixth-harmonic
phases are aligned across individual
chirps before thresholding.

\subsection{Phase coherence of the breathing information}
\label{subsec:breathing_coherence}

For each selected chirp, we consider the
continuous breathing information
$I_b^{(i)}(\beta,\lambda)$, where
$i=1,\ldots,N_{\rm sel}$ labels the chirps
and $N_{\rm sel}=123$.

At fixed ecliptic latitude $\beta$, we
use $N_\lambda^{\rm diag}=36$ uniformly
spaced longitude samples
$\lambda_k^{\rm diag}$, with
$k=0,\ldots,N_\lambda^{\rm diag}-1$.
The superscript ``diag'' denotes this
auxiliary diagnostic sampling, distinct
from the 768-longitude sky map.

For the $i$th chirp, the sixth-order
Fourier coefficient of the logarithmic
breathing information is
\begin{equation}
    c_{b,6}^{(i)}(\beta)
    =
    \frac{1}{N_\lambda^{\rm diag}}
    \sum_{k=0}^{N_\lambda^{\rm diag}-1}
    \ln\left[
        \frac{
            I_b^{(i)}(\beta,\lambda_k^{\rm diag})
        }{
            I_{\rm ref}
        }
    \right]
    e^{-6\iu\lambda_k^{\rm diag}},
    \label{eq:Ib_fourier}
\end{equation}
where $I_{\rm ref}$ is a fixed,
sky-independent reference with the
same units as $I_b$, taken as unity
in our numerical convention.
Its value does not affect the
non-zero Fourier coefficients.

Following the convention above, we write
\begin{equation}
    c_{b,6}^{(i)}(\beta)
    =
    \frac{A_{b,6}^{(i)}(\beta)}{2}
    e^{\iu\psi_{b,6}^{(i)}(\beta)},
\end{equation}
where
$A_{b,6}^{(i)}=2|c_{b,6}^{(i)}|$
is the sixth-harmonic amplitude,
and
$\psi_{b,6}^{(i)}=\arg c_{b,6}^{(i)}$
is its angular phase. Both belong
to the individual chirp, with
their latitude dependence understood.

We measure how closely these phases
align across the selected chirps through
\begin{equation}
    \begin{aligned}
    \mathcal{C}_{b,6}(\beta)
    =
    \frac{
        \left|
        \sum_{i=1}^{N_{\rm sel}}
        c_{b,6}^{(i)}(\beta)
        \right|
    }{
        \sum_{i=1}^{N_{\rm sel}}
        |c_{b,6}^{(i)}(\beta)|
    }
    =
    \frac{
        \left|
        \sum_{i=1}^{N_{\rm sel}}
        A_{b,6}^{(i)}(\beta)
        e^{\iu\psi_{b,6}^{(i)}(\beta)}
        \right|
    }{
        \sum_{i=1}^{N_{\rm sel}}
        A_{b,6}^{(i)}(\beta)
    }.
    \end{aligned}
    \label{eq:breathing_coherence}
\end{equation}
This amplitude-weighted phase coherence
lies between zero and unity when its
denominator is non-zero. It equals unity
when all non-zero coefficients share
the same phase, and falls as their
complex contributions cancel.
A low coherence does not necessarily
mean weak individual harmonics.

For the full-dynamic Taiji constellation,
$\mathcal{C}_{b,6}>0.998$ at the sampled
latitudes from $35^\circ$ to $43^\circ$.
It then falls to 0.309 at $45^\circ$,
before recovering to 0.885 at
$46^\circ$.

The dip near $45^\circ$ indicates
substantial cancellation among the
sixth-order coefficients of different
chirps. It does not establish a
corresponding decrease in their
individual amplitudes. Meanwhile,
$A_6[F_Q]$ is already small in this
latitude range and shows no
comparable sharp minimum.

The two quantities describe different
aspects of the response.
$\mathcal{C}_{b,6}$ measures the phase
alignment of the continuous breathing
information, whereas $F_Q$ averages
qualification indicators determined
by both the breathing and tensor
information, subject to numerical
validity criteria. Thresholding
changes the harmonic content before
averaging, so their latitude dependence
need not be the same.

\section{Geometry and Coherence of the Sixth Harmonic}
\label{sec:sixth_harmonic_origin}

The pronounced sixth harmonic calls for an
explanation beyond the sky-map statistics.
We first consider the symmetries of an idealised
constellation and how individual Fourier
contributions combine. We then compare the
full detector motion with a rigidly rotating
triangle. The Fourier derivations and
conditional symmetry arguments are given in
Appendix~\ref{app:ensemble_fourier}.

\subsection{Symmetry selection and ensemble enhancement}
\label{subsec:origin_sixth_harmonic}

The prominence of the sixth harmonic cannot
be inferred from the triangular geometry
alone. Consider an idealised static,
coplanar, equal-arm constellation with
real, cyclically symmetric Sagnac-noise
covariance. Let $\mathcal{K}_b^{\rm id}$
denote the corresponding idealised form
of the noise-weighted breathing kernel
$\mathcal{K}_b$ introduced in
Sec.~\ref{sec:method}.

We describe the propagation direction by
a polar angle $\vartheta$, measured from
the constellation normal, and an azimuth
$\varphi$ in the constellation plane.
At fixed frequency and polar angle,
suppose the kernel is invariant under
both a half-turn in $\varphi$ and
cyclic relabelling of the spacecraft:
\begin{equation}
    \begin{aligned}
    \mathcal{K}_b^{\rm id}(\varphi+\pi)
    &=
    \mathcal{K}_b^{\rm id}(\varphi),\\
    \mathcal{K}_b^{\rm id}(\varphi+2\pi/3)
    &=
    \mathcal{K}_b^{\rm id}(\varphi).
    \end{aligned}
\end{equation}
Writing its Fourier expansion as
\begin{equation}
    \mathcal{K}_b^{\rm id}(\varphi)
    =
    \sum_{m\in\mathbb{Z}}
    k_m e^{\iu m\varphi},
\end{equation}
where $k_m$ is the coefficient of
integer order $m$ and $\mathbb{Z}$
denotes the integers, these
invariances require
\begin{equation}
    k_m\ne0
    \quad\Longrightarrow\quad
    m\in6\mathbb{Z}.
\end{equation}

The sixth harmonic is therefore the
lowest non-constant order allowed
by the two assumed symmetries,
though not necessarily the strongest.
The half-turn invariance is an
independent condition on the
noise-weighted kernel; it does not
follow from the threefold symmetry
of the triangle. This selection rule
concerns the constellation-plane
azimuth $\varphi$, not the ecliptic
longitude $\lambda$ of the moving,
inclined and unequal-arm Taiji
constellation.

We next examine the full calculation
at $\beta=35.1361^\circ$, near the
broad midlatitude maximum in
Fig.~\ref{fig:angular_harmonics}.
All 123 selected chirps satisfy
the numerical validity criteria
throughout this latitude ring.
The variation in $F_Q$ is therefore
set by the scalar-fraction threshold.

For the adopted values
$\rho_b^\star/\rho_T=\epsilon_\star=0.005$,
qualification at a valid point
is equivalent to
$I_b^{(i)}>I_T^{(i)}$, where
$I_b^{(i)}$ and $I_T^{(i)}$
are the accumulated breathing
and tensor information for the
$i$th chirp. We introduce
\begin{equation}
    \begin{aligned}
    g_i(\lambda)
    &=
    \ln\left[
        \frac{I_b^{(i)}(\lambda)}
             {I_T^{(i)}(\lambda)}
    \right],\\
    Q_i(\lambda)
    &=
    \mathbf{1}[g_i(\lambda)>0],
    \end{aligned}
\end{equation}
with the latitude held fixed.
Here $\mathbf{1}[\cdot]$ is the
indicator function, equal to
one when its condition holds
and zero otherwise. The
quantity $g_i$ retains the
continuous information lost
when the binary qualification
indicator $Q_i$ is formed.

We evaluate the Fourier coefficients
on this ring using 192 uniformly
spaced longitudes and 384 integration
intervals over one year. For a
quantity $h_i(\lambda)$ associated
with each chirp, let $c_m[h_i]$
be its Fourier coefficient,
defined as in Eq.~\eqref{eq:FQ_fourier}
on the 192-point grid. We measure
the cross-chirp coherence by
\begin{equation}
    \mathcal{C}_m[h]
    =
    \frac{
        \left|
        \sum_{i=1}^{N_{\rm sel}}
        c_m[h_i]
        \right|
    }{
        \sum_{i=1}^{N_{\rm sel}}
        |c_m[h_i]|
    },
\end{equation}
where $N_{\rm sel}=123$ and the
denominator is assumed non-zero.
This is the amplitude-weighted
phase coherence introduced in
Eq.~\eqref{eq:breathing_coherence},
now evaluated on the finer
diagnostic ring.

For the logarithmic breathing
information and the log-ratio
$g_i$, respectively, we obtain
\begin{equation}
    \begin{aligned}
    \mathcal{C}_6[\ln I_b]
    &=0.999983,\\
    \mathcal{C}_6[g]
    &=0.999905.
    \end{aligned}
\end{equation}
Here $\ln I_b$ denotes
$\ln(I_b/I_{\rm ref})$, using
the fixed reference defined in
Eq.~\eqref{eq:Ib_fourier}.
Both values are close to unity,
showing that the sixth-order
coefficients are strongly aligned
across the selected chirps even
before thresholding. Their
amplitudes, however, remain
a separate question.

Since
$F_Q=N_{\rm sel}^{-1}\sum_iQ_i$,
linearity of the Fourier
transform gives
\begin{equation}
    c_m[F_Q]
    =
    \left\langle c_m[Q_i]\right\rangle_i,
\end{equation}
where
$\langle X_i\rangle_i
=N_{\rm sel}^{-1}\sum_i X_i$
denotes the average over the
selected chirps.

With
$A_m[Q_i]=2|c_m[Q_i]|$,
we obtain the exact relation
\begin{equation}
    A_m[F_Q]
    =
    \left\langle A_m[Q_i]\right\rangle_i
    \mathcal{C}_m^Q,
    \qquad
    \mathcal{C}_m^Q
    =
    \frac{
        \left|\sum_i c_m[Q_i]\right|
    }{
        \sum_i |c_m[Q_i]|
    },
    \label{eq:qualified_amplitude_coherence}
\end{equation}
where $\mathcal{C}_m^Q$ is the
phase coherence of the individual
qualification indicators. The
relation holds when the total
individual Fourier amplitude
is non-zero.

Thus the harmonic amplitude of
the ensemble is the mean
single-chirp amplitude multiplied
by the fraction retained through
coherent addition.

On the diagnostic ring, we find
\begin{equation}
    \begin{aligned}
    \frac{
        \langle A_6[Q_i]\rangle_i
    }{
        \langle A_3[Q_i]\rangle_i
    }
    =3.14,
    \qquad
    \frac{\mathcal{C}_6^Q}
         {\mathcal{C}_3^Q}
    =2.13.
    \end{aligned}
\end{equation}
Together, these give the measured
ratio $A_6[F_Q]/A_3[F_Q]=6.68$.
The corresponding ratio from
the formal 768-longitude Stage~6
map is $6.88$. The agreement
provides a useful comparison,
though not a strict convergence
test.

On this ring, the sixth harmonic
exceeds the third through both a
larger mean single-chirp amplitude
and stronger phase alignment.
The latter remains high after
thresholding, with
$\mathcal{C}_6^Q=0.999638$.
Strong cross-chirp sixth-order
coherence is therefore present
in both the continuous information
and the qualification indicators.
Their absolute Fourier phases,
however, need not be the same.

This interpretation concerns
the broad midlatitude structure,
rather than the narrow
high-latitude feature governed
largely by numerical validity
cuts.

\subsection{Annual reorientation and nonrigid deformation}
\label{subsec:constellation_reorientation}

To examine the role of the changing
constellation orientation, we compare
the full spacecraft motion with a
rigidly rotating triangle.

Let $\mathbf{r}_a(t)$ be the position
of spacecraft $a=1,2,3$ at time $t$.
We separate the constellation centroid
$\mathbf{R}(t)$ from the relative
positions $\mathbf{s}_a(t)$:
\begin{equation}
    \begin{aligned}
    \mathbf{r}_a(t)
    =
    \mathbf{R}(t)+\mathbf{s}_a(t),
    \qquad
    \mathbf{R}(t)
    =
    \frac{1}{3}
    \sum_{a=1}^{3}\mathbf{r}_a(t).
    \end{aligned}
    \label{eq:constellation_decomposition}
\end{equation}

At each time, we find the proper
rotation that best maps the initial
triangle onto the instantaneous one.
The Kabsch fit gives
\begin{equation}
    \mathbf{Q}(t)
    =
    \underset{\mathbf{U}\in SO(3)}
    {\operatorname*{arg\,min}}
    \sum_{a=1}^{3}
    \left\|
        \mathbf{s}_a(t)
        -
        \mathbf{U}\mathbf{s}_a(0)
    \right\|^2,
    \label{eq:kabsch_rotation}
\end{equation}
where $SO(3)$ is the group of proper
three-dimensional rotations,
$\mathbf{U}$ is a trial rotation
matrix, and $\|\cdot\|$ denotes
the Euclidean norm. The operator
$\operatorname*{arg\,min}$ selects
the rotation that minimises the
sum of squared distances.

The fitted rotation $\mathbf{Q}(t)$
defines the rotation-only positions
\begin{equation}
    \mathbf{r}_a^{\rm rot}(t)
    =
    \mathbf{R}(0)
    +
    \mathbf{Q}(t)\mathbf{s}_a(0).
    \label{eq:rotation_only_geometry}
\end{equation}
This retains the annual reorientation
of the triangle while keeping its
centroid and shape fixed. It is
a kinematic comparison, not an
independently evolved orbit.

An earlier study of 12 chirps
compared frozen, translation-only,
rotation-only and
translation-plus-rotation geometries.
It suggested that reorientation
was the main contributor to the
breathing-information pattern.
In the instantaneous-frequency
calculation used here, a common
centroid translation produces
a common phase in the response
vectors, which cancels from
the noise-weighted information.
This does not remove annual Doppler
effects from a fully coherent
waveform analysis.

We subsequently compared the
full-dynamic and rotation-only
geometries for all 123 selected
chirps at eight midlatitude rings.
We denote the two geometries
by ``dyn'' and ``rot''.
For each chirp and sky direction,
we define the paired
breathing-information ratio
\begin{equation}
    r_b
    =
    \frac{I_b^{\rm rot}}
         {I_b^{\rm dyn}},
\end{equation}
where both information values
refer to the same chirp and
sky position.

Table~\ref{tab:rotation_comparison}
compares the sixth-harmonic
coherences of the two geometries,
calculated as in
Eq.~\eqref{eq:breathing_coherence},
and the median of $r_b$ at
each latitude.

\begin{table}[t]
\caption{
Sixth-harmonic coherence of the breathing
information for the full-dynamic (dyn)
and rotation-only (rot) geometries.
Each latitude contains 123 chirps
and 36 longitudes. The last column
gives the median paired
breathing-information ratio over
4428 chirp--direction evaluations.
}
\label{tab:rotation_comparison}
\begin{ruledtabular}
\begin{tabular}{cccc}
$\beta$ (deg) &
$\mathcal{C}_{b,6}^{\rm dyn}$ &
$\mathcal{C}_{b,6}^{\rm rot}$ &
$\operatorname{med}(r_b)$ \\
\hline
35   & 0.999984 & 0.999982 & 1.000583 \\
40   & 0.999877 & 0.999859 & 1.001111 \\
42   & 0.999514 & 0.999439 & 1.001473 \\
43   & 0.998812 & 0.998579 & 1.001591 \\
43.5 & 0.949397 & 0.949532 & 1.001583 \\
44   & 0.707562 & 0.706962 & 1.001600 \\
45   & 0.309084 & 0.319081 & 1.001585 \\
46   & 0.884837 & 0.890239 & 1.001580 \\
\end{tabular}
\end{ruledtabular}
\end{table}

Here $\operatorname{med}$ denotes
the sample median. The two
geometries give very similar
coherence values, including
the sharp decline near $45^\circ$.
This agreement concerns the
degree of phase alignment
within each ensemble; it
does not alone establish
equality of their absolute
Fourier phases.

Across the 35\,424 paired
evaluations, the median
breathing-information ratio is
\begin{equation}
    \operatorname{med}(r_b)
    =
    1.001365,
\end{equation}
with 10th and 90th percentiles
of 0.991319 and 1.007455.
Rigid reorientation therefore
reproduces the overall breathing
information closely and retains
the principal features of its
sixth-harmonic coherence
in the tested region.

The qualified classifications
are less stable. Of the
35\,424 paired evaluations,
2747 (7.75\%) change their
qualification status.
The full-dynamic geometry
qualifies in 32\,256 cases,
compared with 31\,631 for
rotation only. Among the
disagreements, 1686 qualify
only under full dynamics,
while 1061 qualify only
under rigid rotation.

Qualification depends on the ratio
$I_T/I_b$, not on $I_b$ alone.
Thus close agreement in the breathing
information does not guarantee
identical classifications: a small
change in either information term
can reverse the outcome for a point
close to the 0.5\% threshold.

Similar cross-chirp coherence does not
necessarily imply agreement in the
Fourier phases of individual chirps.
We therefore compare the two geometries
through the paired phase difference
\begin{equation}
    \Delta\psi_i(\beta)
    =
    \arg\left[
        c_{b,6}^{(i),\rm rot}(\beta)
        \left(c_{b,6}^{(i),\rm dyn}(\beta)\right)^*
    \right],
    \label{eq:paired_phase_difference}
\end{equation}
where the asterisk denotes complex
conjugation and the argument takes
its principal value. The difference
is defined for non-zero paired
coefficients.

At $\beta=45^\circ$, the median
absolute phase difference is
$0.364^\circ$. Results at nearby
latitudes are given in
Appendix~\ref{app:phase_diagnostics}.
The small median difference supports
the rotation-only approximation
beyond the agreement in coherence alone.

Taken together, these comparisons show
that rigid reorientation reproduces
much of the breathing-information
structure in the sampled midlatitude
region, though not every qualified
outcome. Whether this agreement extends
across the sky remains untested.

\section{Robustness and Limitations}
\label{sec:robustness}

The selected chirp sample is stable under the
tested sky-grid refinement. All 123 tracks remain
above the 90\% qualified-coverage threshold when
the grid is increased from $48\times96$ to
$384\times768$. Their mean coverage rises from
92.2286\% to 93.3101\%, a difference of
1.0815 percentage points. The classifications
are therefore preserved, although the coverage
values have not fully converged.

The independent parameter-space refinement in
Appendix~\ref{app:parameter_refinement} provides
a complementary check. The local and wider scans
agree exactly at their 189 common parameter points,
but both use the same coarse sky resolution.
Moreover, the 3117 tracks rejected in the wider
survey were not recomputed on the finer sky grid.
We therefore cannot claim convergence of the
full parameter-space boundary.

The angular diagnostics have a separate sampling
restriction. The harmonics in
Fig.~\ref{fig:angular_harmonics} use 768 longitudes
per latitude ring, whereas the breathing-information
coherence and rotation-only comparisons use
36 longitudes at eight selected latitudes.
The 192-longitude diagnostic in
Sec.~\ref{subsec:origin_sixth_harmonic} uses
a coarser temporal grid and does not establish
convergence of the 36-longitude phase analysis.
A supplementary principal-axis analysis of the sixth-harmonic
coefficients, including a comparison between the full-dynamic
and rotation-only models, is presented in
Appendix~\ref{app:projection_checks}.
The geometrical comparison remains confined
to the sampled midlatitude region.

The resolving-power maps depend on operational
choices. The 0.5\% scalar-fraction threshold,
the 90\% sky-coverage requirement, the conditioning
cut $\chi\geq0.05$, and the minimum 95\%
retained observing duration are prescribed
criteria rather than fundamental detector
thresholds. In particular, directions excluded
by poor tensor-null conditioning cannot be
identified as physical blind spots. The extent
of the validity-limited bands may change if
these criteria are altered.

The calculation assumes a sufficiently well-known
tensor chirp and a weak breathing component
following the same frequency evolution.
We use a leading-order inspiral model,
instantaneous-frequency detector responses,
first-generation TDI-type combinations and
secondary instrumental noises. A coherent joint
parameter estimation including higher-order
waveforms, second-generation TDI and detector
uncertainties is beyond the present calculation.
The reference breathing SNR of five is an
operational resolving criterion, not a calibrated
detection significance.

Finally, the tensor SNR is fixed separately
for each track and sky direction. The resulting
maps describe conditional detector resolving
power, not the distribution of astrophysical
sources. The 123 selected tracks are points
on a parameter grid, rather than a source
population. The results therefore cannot be
converted directly into detection rates or
constraints on GQFT couplings.

\section{Conclusion}
\label{sec:conclusion}

We have studied Taiji's sky-dependent resolving
power for the transverse scalar mode using a
source-tracked tensor-null response. Of the 3240
chirp tracks surveyed, 123 achieve at least
90\% qualified sky coverage at a scalar-fraction
threshold of 0.5\%. All 123 remain above this
coverage threshold on the finer grid of
294\,912 equal-area sky directions. Across
79.94\% of that sky grid, every selected chirp
qualifies. These results are conditional on
the surveyed chirp parameters and a tensor
SNR fixed at 1000 separately for each track
and sky direction.

The qualified sky coverage is far from uniform.
At intermediate ecliptic latitudes, its broad
depressions arise where valid responses fail
the scalar-fraction threshold. The narrow
bands around $|\beta|\simeq55^\circ$--$60^\circ$,
by contrast, largely follow the numerical
validity cuts and should not be mistaken for
physical blind directions. Both effects leave
their mark on the angular harmonics, although
their origins are different. On a representative
midlatitude ring, the prominence of the sixth
harmonic over the third comes from a larger
mean single-chirp amplitude and stronger
phase coherence across the selected chirps.
Strong sixth-order coherence is found in
the continuous breathing information before
thresholding and in the resulting qualification
indicators.

In the eight midlatitude rings examined,
a rigid-rotation model closely reproduces
the continuous breathing information and its
sixth-harmonic coherence. The paired Fourier
phases also remain close, even near the
coherence minimum at $45^\circ$. Annual
reorientation therefore appears to organise
much of the breathing response in this region.
Nevertheless, 7.75\% of the paired qualification
outcomes differ from those of the full-dynamic
geometry. This is not inconsistent with the
close agreement in $I_b$: qualification is
determined by the validity criteria and, at
valid points, by the full ratio $I_T/I_b$.

Our results describe the conditional resolving
power of the adopted Taiji response model,
rather than the detection prospects of an
astrophysical source population. The selected
tracks are points in parameter space, and
their sky coverage cannot be translated
directly into detection rates or constraints
on scalar gravitational-wave couplings.
Extending this analysis to realistic sources
will require more complete waveform and
instrumental modelling, together with
joint parameter estimation.

\begin{acknowledgments}
The authors acknowledge HIAS for access to the ``Quantum Universe
Physical Simulation Platform''. B.-X. G. acknowledges support from
the National Natural Science Foundation of China (NSFC) under Grant
No.~12505066. Z. C. acknowledges support from the National Key
Research and Development Program of China under Grant
No.~2021YFC2203001 and the National Natural Science Foundation of
China (NSFC) under Grant No.~12475049.
\end{acknowledgments}

\clearpage
\appendix

\section{Parameter-Space Selection and Numerical Validation}
\label{app:parameter_refinement}

We examined the boundary of the favourable chirp
region with a separate, finer parameter scan covering
\begin{equation}
    0.1\leq\mathcal{M}_c/M_\odot\leq4.5,
    \qquad
    47\leq f_0/{\rm mHz}\leq52.
\end{equation}
The grid contains $45\times41=1845$ tracks, spaced
by $0.1M_\odot$ and $0.125\,{\rm mHz}$. Each was
evaluated using the same $48\times96$ equal-area
sky grid and selection criteria as the wider survey.

\begin{figure}[t]
    \centering
    \includegraphics[width=0.75\columnwidth]
    {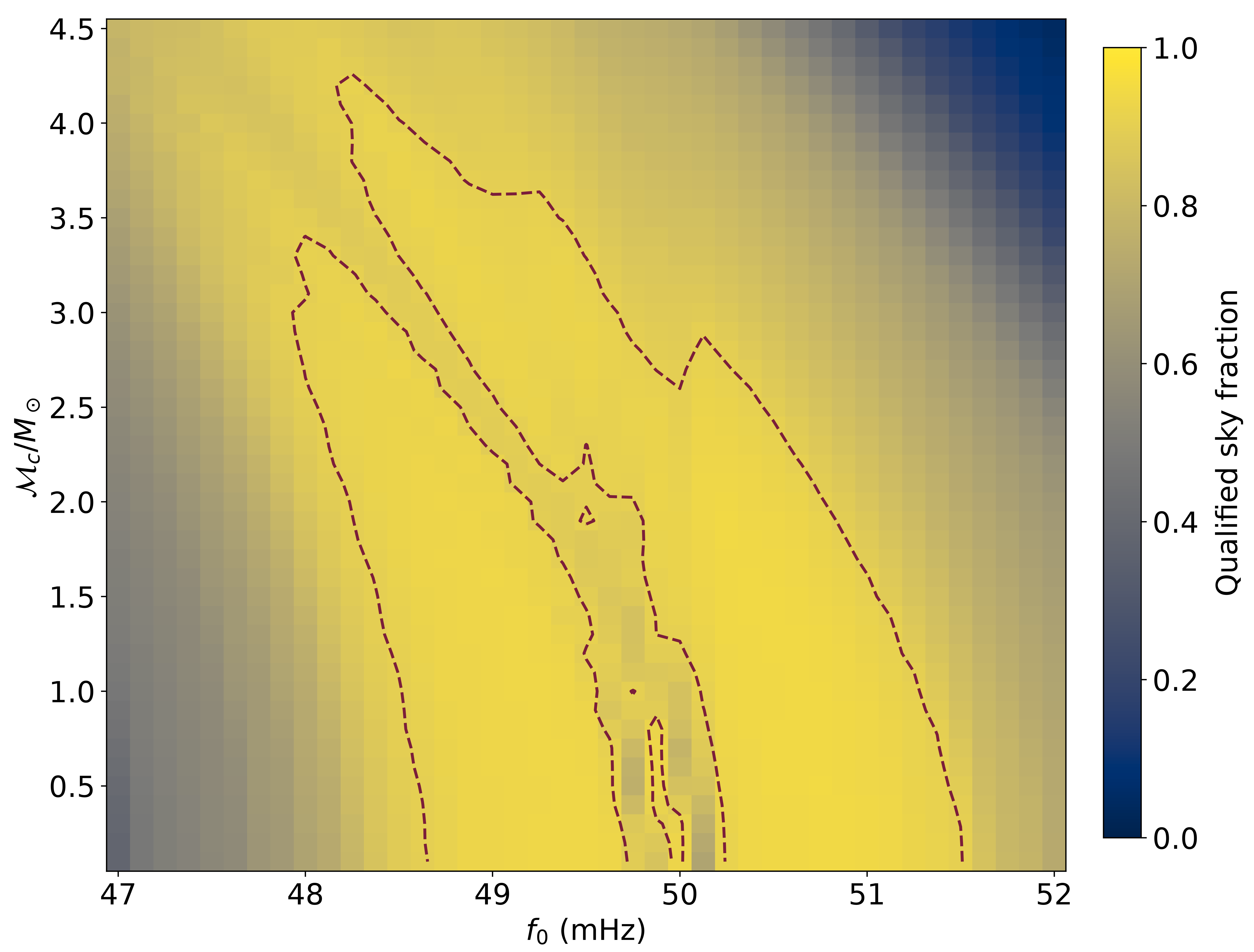}
    \caption{
    Qualified sky coverage in the locally refined
    chirp-parameter region. The $45\times41$ scan
    uses 4608 equal-area sky directions per track.
    The dashed contour denotes $C_Q=0.90$.
    The refinement is in chirp parameters, with
    the angular resolution held fixed.
    }
    \label{fig:parameter_refinement}
\end{figure}

Figure~\ref{fig:parameter_refinement} shows the
resulting qualified sky coverage. The dashed
contour marks $C_Q=0.90$. The denser sampling
reveals an uneven boundary, with narrow features
that are less apparent on the wider grid.
Of the 1845 tracks, 596 meet the coverage
requirement. The highest qualifying chirp mass
is $4.2M_\odot$, compared with $4.1M_\odot$
in the wider survey. These results belong to
a separate parameter grid and are not included
in the 123-track ensemble used in the main text.

The local and wider scans have 189 parameter points
in common. Their valid and qualified sky counts
agree exactly at every common point, providing a
check on the repeatability of the calculation.
This agreement is obtained at identical angular
resolution and should not be confused with a
sky-grid convergence test.

For the latter, we compare the 123 tracks selected
in the wider survey with their independently
computed results on the $384\times768$ sky grid.
All 123 remain above the 90\% coverage threshold.
Their qualified coverages increase by
0.1116--2.1593 percentage points, with a median
increase of 1.0756 percentage points.

The selected sample is thus stable under the
tested angular refinement, although the coverage
values show a systematic upward shift. The
location of the parameter-space boundary is
less firmly established: the local scan retains
the coarse sky resolution, while the finer
sky calculation covers only the 123 previously
selected tracks. Neither test provides a
strict convergence bound for the full boundary.

\section{Conditional Sky Statistics}
\label{app:conditional_sky}

The qualified fraction $F_Q$ includes both tracks that
fail the scalar-fraction threshold and those excluded
by the response-validity criteria. To separate these
effects, we consider the conditional fraction
$F_{Q|V}$ defined in
Eq.~\eqref{eq:conditional_qualified_fraction}.

\begin{figure*}[t]
    \centering
    \includegraphics[width=0.8\textwidth]
    {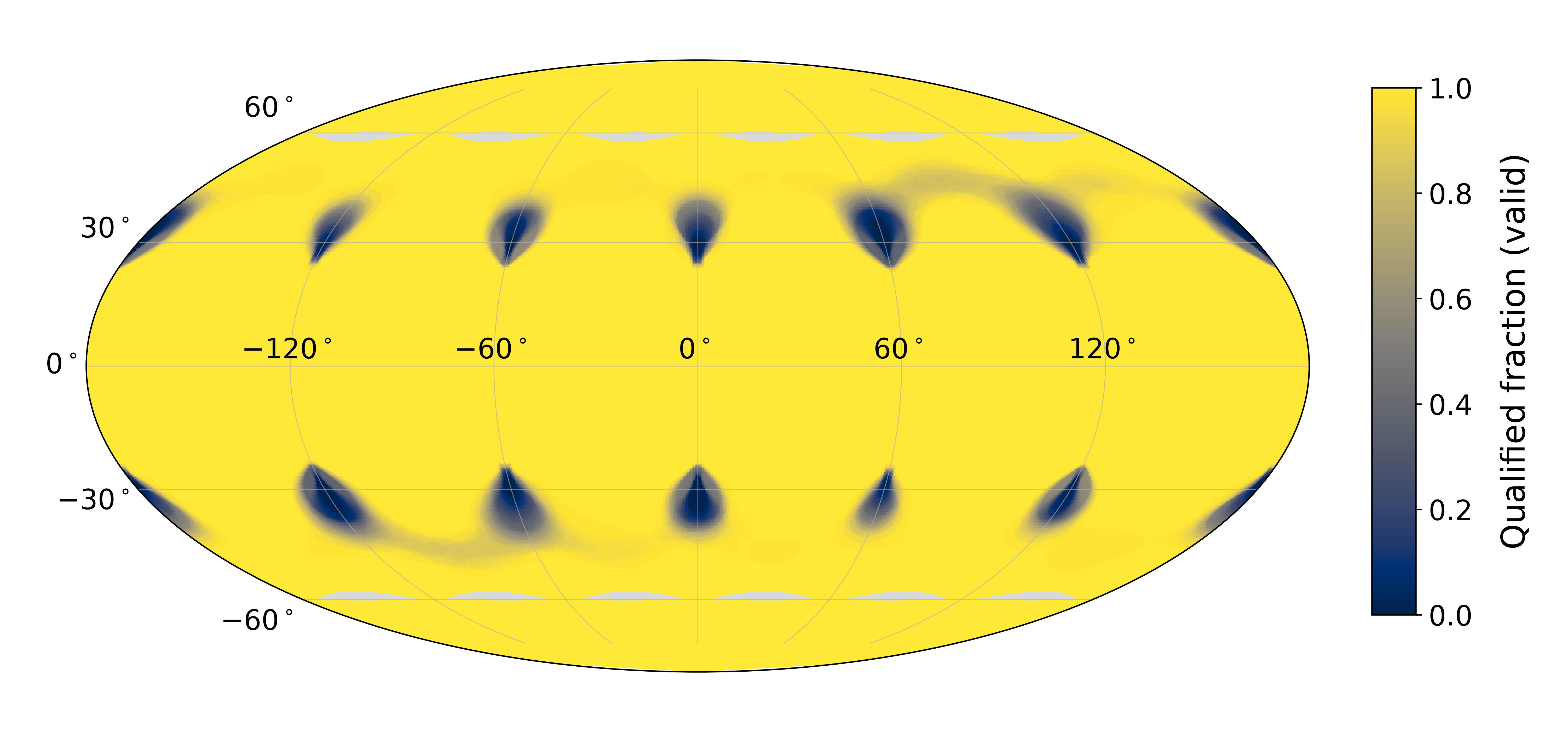}
    \caption{
    Qualified fraction among valid tracks,
    $F_{Q|V}$, for the 123 selected chirps.
    The map uses the same 294\,912 equal-area
    directions as Fig.~\ref{fig:sky_fractions}.
    Only tracks satisfying the response-validity
    criteria enter the denominator. Directions
    with no valid tracks are left undefined and
    shown as masked regions.
    }
    \label{fig:conditional_sky}
\end{figure*}

Figure~\ref{fig:conditional_sky} shows this quantity
for the 123 selected chirps. The midlatitude
depressions remain clearly visible, since all tracks
are valid there and $F_{Q|V}=F_Q$. Around
$|\beta|=55^\circ$--$60^\circ$, by contrast,
every valid track also qualifies, giving
$F_{Q|V}=1$ wherever it is defined. The narrow
bands seen in the valid-fraction map therefore
do not indicate a loss of resolving power among
the responses that pass the adopted validity cuts.

There are 3554 sky cells, or 1.2051\% of the
full grid, for which none of the selected tracks
is valid. These cells have no defined conditional
fraction and are not assigned zero. Over the
remaining directions, the equal-area mean of
$F_{Q|V}$ is 95.8431\%. This differs slightly
from the pooled qualified-to-valid ratio of
95.7843\%, since the latter weights each sky
cell by its number of valid tracks.

The conditional map thus preserves the
threshold-limited midlatitude structure while
removing the apparent losses caused solely by
the validity cuts. It does not recover the
breathing response in excluded directions;
those remain outside the numerical domain
considered here.

\section{Fourier Amplitudes and Ensemble Coherence}
\label{app:ensemble_fourier}

We derive the relations used in
Sec.~\ref{subsec:origin_sixth_harmonic}
to separate individual harmonic amplitudes
from their coherence across the selected
chirps. We also examine the effect of
thresholding and the conditional symmetry
selection of the sixth harmonic.

\subsection{Ensemble averaging and harmonic amplitudes}

Consider a fixed ecliptic latitude $\beta$
at which all $N_{\rm sel}=123$ selected
chirps satisfy the numerical validity
criteria. Let $Q_i(\lambda)$ be the
binary qualification indicator for chirp
$i=1,\ldots,N_{\rm sel}$, where $\lambda$
is ecliptic longitude. The qualified
fraction is
\begin{equation}
    F_Q(\lambda)
    =
    \frac{1}{N_{\rm sel}}
    \sum_{i=1}^{N_{\rm sel}}Q_i(\lambda).
    \label{eq:app_FQ_average}
\end{equation}

For the diagnostic calculation, we use
$N_\lambda^{\rm ring}=192$ uniformly
spaced longitudes,
\begin{equation}
    \lambda_k
    =
    \lambda_0
    +
    \frac{2\pi k}{N_\lambda^{\rm ring}},
    \qquad
    k=0,\ldots,N_\lambda^{\rm ring}-1,
\end{equation}
where $\lambda_0$ is the first sampled
longitude and $k$ is the sample index.

For a real angular function $h(\lambda)$,
the complex Fourier coefficient of
integer order $m$ is
\begin{equation}
    c_m[h]
    =
    \frac{1}{N_\lambda^{\rm ring}}
    \sum_{k=0}^{N_\lambda^{\rm ring}-1}
    h(\lambda_k)e^{-\iu m\lambda_k},
    \label{eq:app_fourier_definition}
\end{equation}
where $\iu^2=-1$.

Substituting Eq.~\eqref{eq:app_FQ_average}
and interchanging the finite sums gives
\begin{equation}
    \begin{aligned}
    c_m[F_Q]
    &=
    \frac{1}{N_\lambda^{\rm ring}}
    \sum_k
    \left[
        \frac{1}{N_{\rm sel}}
        \sum_i Q_i(\lambda_k)
    \right]
    e^{-\iu m\lambda_k}\\
    &=
    \frac{1}{N_{\rm sel}}
    \sum_i
    \left[
        \frac{1}{N_\lambda^{\rm ring}}
        \sum_k Q_i(\lambda_k)
        e^{-\iu m\lambda_k}
    \right]\\
    &=
    \frac{1}{N_{\rm sel}}
    \sum_i c_m[Q_i].
    \end{aligned}
    \label{eq:appendix_fourier_linearity}
\end{equation}

Thus the Fourier coefficient of the
qualified fraction is the mean of
the individual complex coefficients.
The same is not generally true of
their magnitudes.

For the positive harmonic orders
$0<m<N_\lambda^{\rm ring}/2$
considered here, define
\begin{equation}
    A_m[h]=2|c_m[h]|.
\end{equation}
The amplitude of the ensemble is then
\begin{equation}
    A_m[F_Q]
    =
    \frac{2}{N_{\rm sel}}
    \left|\sum_i c_m[Q_i]\right|,
    \label{eq:app_ensemble_amplitude}
\end{equation}
whereas the mean individual amplitude is
\begin{equation}
    \left\langle A_m[Q_i]\right\rangle_i
    =
    \frac{2}{N_{\rm sel}}
    \sum_i|c_m[Q_i]|.
    \label{eq:app_mean_amplitude}
\end{equation}
Here
$\langle X_i\rangle_i
=N_{\rm sel}^{-1}\sum_iX_i$
denotes the average over the selected
chirps.

The difference arises because complex
coefficients can cancel when their
phases are not aligned. To see this,
write each non-zero coefficient as
\begin{equation}
    c_m[Q_i]
    =
    \frac{A_m[Q_i]}{2}
    e^{\iu\psi_m[Q_i]},
    \qquad
    \psi_m[Q_i]
    =
    \arg c_m[Q_i],
\end{equation}
where $\psi_m[Q_i]$ is the angular
Fourier phase of the $i$th
qualification indicator.

The amplitude-weighted coherence is
\begin{equation}
    \begin{aligned}
    \mathcal{C}_m^Q
    =
    \frac{
        \left|\sum_i c_m[Q_i]\right|
    }{
        \sum_i|c_m[Q_i]|
    }
    =
    \frac{
        \left|
        \sum_i A_m[Q_i]
        e^{\iu\psi_m[Q_i]}
        \right|
    }{
        \sum_i A_m[Q_i]
    }.
    \end{aligned}
    \label{eq:appendix_qualification_coherence}
\end{equation}
This quantity is defined when its
denominator is non-zero.

The triangle inequality gives
\begin{equation}
    \left|\sum_i c_m[Q_i]\right|
    \leq
    \sum_i|c_m[Q_i]|,
\end{equation}
and hence
$
    0\leq\mathcal{C}_m^Q\leq1.
$
The upper bound is reached when
all non-zero coefficients share
a common phase. Smaller values
indicate cancellation among their
complex contributions.

Combining
Eqs.~\eqref{eq:app_ensemble_amplitude}
and \eqref{eq:app_mean_amplitude},
we find
\begin{equation}
    \begin{aligned}
    A_m[F_Q]
    =
    \frac{2}{N_{\rm sel}}
    \left|\sum_i c_m[Q_i]\right|
    =
    \left[
        \frac{2}{N_{\rm sel}}
        \sum_i|c_m[Q_i]|
    \right]
    \frac{
        \left|\sum_i c_m[Q_i]\right|
    }{
        \sum_i|c_m[Q_i]|
    }
    =
    \left\langle A_m[Q_i]\right\rangle_i
    \mathcal{C}_m^Q.
    \end{aligned}
    \label{eq:appendix_amplitude_identity}
\end{equation}

This is an exact identity for
coefficients evaluated on the same
longitude grid. It separates the
mean single-chirp harmonic amplitude
from the coherence retained under
ensemble averaging.

For two positive harmonic orders
$m$ and $n$, with non-zero
denominators, it follows that
\begin{equation}
    \frac{A_m[F_Q]}{A_n[F_Q]}
    =
    \frac{
        \left\langle A_m[Q_i]\right\rangle_i
    }{
        \left\langle A_n[Q_i]\right\rangle_i
    }
    \frac{
        \mathcal{C}_m^Q
    }{
        \mathcal{C}_n^Q
    }.
    \label{eq:appendix_harmonic_ratio}
\end{equation}

For $m=6$ and $n=3$, the two
factors measured on the diagnostic
ring at $\beta=35.1361^\circ$
are 3.14 and 2.13, respectively.
Their unrounded values give
$A_6[F_Q]/A_3[F_Q]=6.68$,
as reported in
Sec.~\ref{subsec:origin_sixth_harmonic}.

The decomposition itself is exact.
The relative importance of
individual amplitudes and
phase coherence is determined
by the calculated detector response.

\subsection{Coherence before and after thresholding}

The same coherence measure applies
to the continuous information before
the qualification threshold is imposed.

For each chirp, define
\begin{equation}
    h_i^{(b)}(\lambda)
    =
    \ln\left[
        \frac{I_b^{(i)}(\lambda)}
             {I_{\rm ref}}
    \right],
    \label{eq:app_log_breathing}
\end{equation}
where $I_b^{(i)}$ is the accumulated
breathing information and
$I_{\rm ref}$ is the fixed,
sky-independent reference introduced
in Eq.~\eqref{eq:Ib_fourier}.

Changing $I_{\rm ref}$ adds a
constant to $h_i^{(b)}$.
For the uniformly spaced longitudes
defined above,
\begin{equation}
    \begin{aligned}
    \sum_{k=0}^{N_\lambda^{\rm ring}-1}
    e^{-\iu m\lambda_k}
    =
    e^{-\iu m\lambda_0}
    \sum_{k=0}^{N_\lambda^{\rm ring}-1}
    e^{-2\pi\iu mk/N_\lambda^{\rm ring}}
    =0,
    \end{aligned}
    \label{eq:app_constant_fourier}
\end{equation}
for integer orders satisfying
$0<|m|<N_\lambda^{\rm ring}$.
Thus the non-zero Fourier coefficients
considered here do not depend on
the chosen reference.

The continuous quantity entering
the qualification test is
\begin{equation}
    g_i(\lambda)
    =
    \ln\left[
        \frac{I_b^{(i)}(\lambda)}
             {I_T^{(i)}(\lambda)}
    \right],
    \label{eq:app_logratio}
\end{equation}
where $I_T^{(i)}$ is the accumulated
tensor information of the same chirp.
Both information quantities are
positive on the valid ring.

Using the same reference for
both quantities gives
\begin{equation}
    g_i
    =
    \ln\left(\frac{I_b^{(i)}}{I_{\rm ref}}\right)
    -
    \ln\left(\frac{I_T^{(i)}}{I_{\rm ref}}\right).
\end{equation}
By Fourier linearity,
\begin{equation}
    \begin{aligned}
    c_m[g_i]
    =
    c_m[h_i^{(b)}]
    -
    c_m\left[
        \ln\left(
        \frac{I_T^{(i)}}{I_{\rm ref}}
        \right)
    \right].
    \end{aligned}
    \label{eq:appendix_logratio_fourier}
\end{equation}

For any collection of per-chirp
angular functions $h_i$, define
\begin{equation}
    \mathcal{C}_m[h]
    =
    \frac{
        \left|\sum_i c_m[h_i]\right|
    }{
        \sum_i|c_m[h_i]|
    },
    \label{eq:app_continuous_coherence}
\end{equation}
when the denominator is non-zero.

The quantities
$\mathcal{C}_6[\ln I_b]$ and
$\mathcal{C}_6[g]$ therefore measure
the alignment of the sixth-order
coefficients of two different
continuous functions. Their
near-unity values in
Sec.~\ref{subsec:origin_sixth_harmonic}
establish strong cross-chirp
coherence in each case.

At the diagnostic latitude, all
selected chirps are numerically
valid. The qualification indicator
is consequently
\begin{equation}
    Q_i(\lambda)
    =
    \mathbf{1}[g_i(\lambda)>0],
    \label{eq:app_threshold_indicator}
\end{equation}
where $\mathbf{1}[\cdot]$ equals
one if its condition is satisfied
and zero otherwise.

Its Fourier coefficient is
\begin{equation}
    c_m[Q_i]
    =
    \frac{1}{N_\lambda^{\rm ring}}
    \sum_{k=0}^{N_\lambda^{\rm ring}-1}
    \mathbf{1}[g_i(\lambda_k)>0]
    e^{-\iu m\lambda_k}.
    \label{eq:app_threshold_fourier}
\end{equation}

Unlike Fourier transformation
and ensemble averaging,
thresholding is nonlinear.
The coefficient $c_m[Q_i]$
cannot, in general, be determined
from $c_m[g_i]$ alone.

For example, adding a constant
to $g_i$ leaves its non-zero
Fourier coefficients unchanged,
but may change the longitudes
at which $g_i>0$. The Fourier
coefficients of the resulting
qualification indicator can
therefore change.

It follows that strong coherence
before and after thresholding
does not imply that the
corresponding Fourier phases
are identical. In particular,
high values of
$\mathcal{C}_6[g]$ and
$\mathcal{C}_6^Q$ establish
phase alignment within each
ensemble, not necessarily
between the two ensembles.

Thresholding may alter both
the amplitudes and the angular
phases of the individual
Fourier coefficients. Their
ensemble coherence must
therefore be assessed separately.

\subsection{Conditional selection of the sixth harmonic}

We finally derive the conditional
selection rule discussed in
Sec.~\ref{subsec:origin_sixth_harmonic}.

Consider an idealised static,
coplanar, equal-arm constellation.
Let $\mathcal{K}_b^{\rm id}(\varphi)$
be its noise-weighted breathing
kernel at fixed frequency and
polar angle, where $\varphi$
denotes the propagation azimuth
in the constellation plane.

Suppose the kernel is invariant
under both a half-turn and a
rotation by $2\pi/3$:
\begin{equation}
    \begin{aligned}
    \mathcal{K}_b^{\rm id}(\varphi+\pi)
    &=
    \mathcal{K}_b^{\rm id}(\varphi),\\
    \mathcal{K}_b^{\rm id}(\varphi+2\pi/3)
    &=
    \mathcal{K}_b^{\rm id}(\varphi).
    \end{aligned}
\end{equation}

Expand the kernel as
\begin{equation}
    \mathcal{K}_b^{\rm id}(\varphi)
    =
    \sum_{m\in\mathbb{Z}}
    k_m e^{\iu m\varphi},
    \label{eq:app_kernel_expansion}
\end{equation}
where $k_m$ is the complex
Fourier coefficient of integer
order $m$, and $\mathbb{Z}$
denotes the set of integers.

Under an azimuthal shift
$\varphi\mapsto\varphi+\alpha$,
where $\alpha$ is a fixed angle,
\begin{equation}
    \mathcal{K}_b^{\rm id}(\varphi+\alpha)
    =
    \sum_{m\in\mathbb{Z}}
    k_m e^{\iu m\alpha}
    e^{\iu m\varphi}.
\end{equation}

If the kernel is invariant
under this shift, uniqueness
of the Fourier coefficients
requires
\begin{equation}
    k_m\left(e^{\iu m\alpha}-1\right)
    =0.
\end{equation}

Applying the two assumed
invariances yields
\begin{equation}
    \begin{aligned}
    k_m\left(e^{\iu m\pi}-1\right)
    =0,\qquad
    k_m\left(e^{2\pi\iu m/3}-1\right)
    =0.
    \end{aligned}
    \label{eq:app_symmetry_constraints}
\end{equation}

For $k_m\ne0$, both exponential
factors must equal unity.
The first condition requires
$m$ to be even, while the
second requires $m$ to be
divisible by three. Hence
\begin{equation}
    k_m\ne0
    \quad\Longrightarrow\quad
    m\in6\mathbb{Z}.
    \label{eq:app_sixfold_selection}
\end{equation}

The sixth harmonic is thus
the lowest non-constant order
allowed by the two assumed symmetries.
The half-turn invariance is an
independent condition on the
noise-weighted kernel; it does not
follow from the threefold symmetry
alone. This argument neither fixes
the amplitude nor establishes that
the full noise-weighted response of
the moving Taiji constellation obeys
these invariances.

The prominence of the sixth harmonic
in the actual sky map must therefore
be understood from the full response
calculation.

\section{Geometrical Comparisons and Paired Phases}
\label{app:phase_diagnostics}

We give details of the simplified geometries
and the paired Fourier phases used in
Sec.~\ref{subsec:constellation_reorientation}.
These checks concern the breathing information
and do not by themselves determine the
qualified fraction.

Besides the full-dynamic constellation,
we consider four simplified geometries:
frozen, translation-only, rotation-only
and translation-plus-rotation. With the
centroid $\mathbf{R}(t)$, relative spacecraft
positions $\mathbf{s}_a(t)$ and fitted
rotation $\mathbf{Q}(t)$ defined in
Sec.~\ref{subsec:constellation_reorientation},
the spacecraft positions are
\begin{align}
    \mathbf{r}_a^{\rm fro}(t)
    &=\mathbf{R}(0)+\mathbf{s}_a(0), \nonumber\\
    \mathbf{r}_a^{\rm trans}(t)
    &=\mathbf{R}(t)+\mathbf{s}_a(0), \nonumber\\
    \mathbf{r}_a^{\rm rot}(t)
    &=\mathbf{R}(0)+\mathbf{Q}(t)\mathbf{s}_a(0),
    \nonumber\\
    \mathbf{r}_a^{\rm tr+rot}(t)
    &=\mathbf{R}(t)+\mathbf{Q}(t)\mathbf{s}_a(0).
    \label{eq:geometry_counterfactuals}
\end{align}
The full-dynamic geometry retains both
centroid motion and changes in the shape
of the triangle.

An initial comparison with 12 diagnostic
chirps suggested that reorientation was
the main contributor to the angular
breathing-information pattern. In the
instantaneous-frequency calculation, a
common centroid translation adds a common
phase to the response vectors, which
cancels from the noise-weighted information.
This does not remove annual Doppler effects
from a coherent waveform analysis.
The rotation-only model is a kinematic
comparison, not an independently evolved orbit.

The comparison was extended to all 123
selected chirps at eight midlatitude rings,
as reported in
Table~\ref{tab:rotation_comparison}.
Across the 35\,424 paired chirp--direction
evaluations, the geometric mean of
$I_b^{\rm rot}/I_b^{\rm dyn}$ is 1.000075.
Qualification is based on the validity
criteria and, at valid points, on the
ratio $I_T/I_b$. Agreement in $I_b$
alone therefore does not imply
identical qualification outcomes.

To compare the angular Fourier phases
of the two geometries, we use the paired
difference defined in
Eq.~\eqref{eq:paired_phase_difference}.
Table~\ref{tab:paired_phase_diagnostics}
gives the median absolute difference at
five latitudes around the coherence minimum.
The median phase difference remains
small even where cross-chirp coherence
is low.

\begin{table}[t]
\caption{
Median absolute sixth-harmonic Fourier phase
difference between the rotation-only and
full-dynamic geometries, over the 123 selected
chirps at each latitude. Each geometry uses
36 longitude samples per ring.
}
\label{tab:paired_phase_diagnostics}
\begin{ruledtabular}
\begin{tabular}{cc}
$\beta$ (deg) &
$\operatorname{med}|\Delta\psi_i|$ (deg) \\
\hline
43.0 & 0.115 \\
43.5 & 0.203 \\
44.0 & 0.254 \\
45.0 & 0.364 \\
46.0 & 0.237 \\
\end{tabular}
\end{ruledtabular}
\end{table}

These results support the role of annual
reorientation in the tested midlatitude region.
They do not establish the same agreement
throughout the sky.

\section{Principal-Axis Projection of the Sixth-Harmonic Coefficients}
\label{app:projection_checks}

We examine the distribution of the
sixth-harmonic Fourier coefficients
at $\beta=45^\circ$, where their
cross-chirp coherence has a sharp minimum.

Let
$z_i=c_{b,6}^{(i)}(45^\circ)$
denote the coefficient of the $i$th
selected chirp, calculated using
36 equally spaced longitudes.
We choose the principal axis
by maximising the sum of squared
projections,
\begin{equation}
    \varphi_\star
    =
    \underset{\varphi}
    {\operatorname*{arg\,max}}
    \sum_{i=1}^{N_{\rm sel}}
    \left\{
        \operatorname{Re}
        \left[
            z_i e^{-\iu\varphi}
        \right]
    \right\}^{2}.
\end{equation}
Equivalently,
\begin{equation}
    \varphi_\star
    =
    \frac{1}{2}
    \arg\left(\sum_i z_i^2\right)
    \pmod{\pi}.
    \label{eq:principal_phase_axis}
\end{equation}
We orient the axis towards the
sum of the coefficients, giving
$\varphi_\star=-0.416112^\circ$.

The fraction of squared amplitude
projected onto this axis is
\begin{equation}
    P_\star
    =
    \frac{
        \sum_i
        \left\{
            \operatorname{Re}
            \left[
                z_i e^{-\iu\varphi_\star}
            \right]
        \right\}^{2}
    }{
        \sum_i |z_i|^2
    }
    =0.995405.
\end{equation}
The coefficients are therefore
almost collinear, although their
cross-chirp coherence is only
$0.309084$. Contributions pointing
in opposite directions account
for much of this cancellation.

For each chirp, we define the
projection sign
\begin{equation}
    s_i
    =
    \operatorname{sgn}
    \left\{
        \operatorname{Re}
        \left[
            z_i e^{-\iu\varphi_\star}
        \right]
    \right\}.
    \label{eq:phase_branch_sign}
\end{equation}
There are 86 positive and
37 negative projections in
the full-dynamic calculation.
Using the same axis for the
rotation-only geometry gives
the same counts, with 121 of
the 123 chirps retaining their
sign.

These signs describe the
distribution of complex Fourier
coefficients. They are not
distinct physical states.
The axis is determined by the
selected chirps and coordinate
convention, rather than by an
intrinsic direction of Taiji.
The near-collinearity of the coefficients,
together with their opposite projection
signs, explains the reduced cross-chirp
coherence at $\beta=45^\circ$.
This provides a geometric description
of the ensemble cancellation without
introducing additional physical modes
or a preferred direction of the detector.

\clearpage
\bibliography{Ref}

\end{document}